\documentclass[aps,prl,reprint,floatfix,amsmath,amssymb,longbibliography]{revtex4-2}
\usepackage{graphicx}
\usepackage{tikz}
\usetikzlibrary{arrows.meta}
\usepackage[hidelinks]{hyperref}
\usepackage{amsthm}

\newtheorem{theorem}{Theorem}
\newtheorem{corollary}{Corollary}
\newtheorem{proposition}{Proposition}
\newtheorem{lemma}{Lemma}

\newcommand{\ket}[1]{\lvert #1\rangle}
\newcommand{\bra}[1]{\langle #1\rvert}
\newcommand{\Z}{\mathbb Z}
\newcommand{\R}{\mathbb R}
\newcommand{\Rp}{R^{\mathrm{prod}}}
\newcommand{\Rm}{R^{\mathrm{marg}}}

\newcommand{\E}{\mathbb E}
\newcommand{\Var}{\operatorname{Var}}
\newcommand{\Tr}{\operatorname{Tr}}
\newcommand{\norm}[1]{\lVert #1\rVert}
\newcommand{\LO}{\mathrm{LO}}
\newcommand{\LOSR}{\mathrm{LOSR}}
\newcommand{\LOCC}{\mathrm{LOCC}}
\definecolor{branchblue}{RGB}{0,114,178}
\definecolor{branchorange}{RGB}{213,94,0}

\begin{document}
\title{Entanglement Entropy Is Not All You Need: Asymptotic Conversion without Communication}
\author{Jingsong Ao}
\affiliation{Institute of Fundamental Technological Research, Polish Academy of Sciences, Pawi\'nskiego 5B, 02-106 Warsaw, Poland}
\author{Aby Philip}
\affiliation{Institute of Fundamental Technological Research, Polish Academy of Sciences, Pawi\'nskiego 5B, 02-106 Warsaw, Poland}
\author{Alexander Streltsov}
\affiliation{Institute of Fundamental Technological Research, Polish Academy of Sciences, Pawi\'nskiego 5B, 02-106 Warsaw, Poland}
\date{\today}

\begin{abstract}
Entanglement entropy completely characterizes asymptotic pure-state transformations under local operations and classical communication. Without communication, we identify two additional spectral features: the varentropy and the closed additive group generated by differences in Schmidt surprisals. The optimal product conversion rate is the minimum of the entropy and varentropy ratios if the target group is contained in the source group, and zero otherwise. Marginal conversion removes the varentropy constraint but preserves the group constraint. Almost every two-qutrit pure state is thus a universal resource, whereas maximally entangled states occupy the lowest class. While pure catalysts offer no advantage in exact transformations, correlated catalysts enable arbitrarily accurate conversion with exact catalyst return whenever entanglement entropy does not increase and the group inclusion condition holds.
\end{abstract}
\maketitle

Under local operations and classical communication (LOCC), the deterministic conversion of bipartite pure states is governed by majorization of their Schmidt probabilities~\cite{Nielsen99}. In the asymptotic limit, entanglement distillation and dilution become reversible, and any two entangled pure states can be interconverted at a rate given by the ratio of their entanglement entropies~\cite{BBPS,PopescuRohrlich}. Beyond entanglement theory, entanglement entropy probes quantum criticality~\cite{VLRK,CalabreseCardy} and topological order~\cite{KitaevPreskill,LevinWen}, admits a geometric description in holography~\cite{RyuTakayanagi,HRT,FLM,EngelhardtWall}, and plays a key role in understanding the fate of information in black hole evaporation~\cite{Page93,Penington,AEMM,AMMZ}.

The LOCC framework allows classical communication between Alice and Bob, whose availability is constrained by the causal relation between the spacetime regions they occupy. For finite-dimensional bipartite pure states, one-way classical communication is sufficient to realize any deterministic LOCC conversion~\cite{Nielsen99,LoPopescuOneWay}. A black hole event horizon, for instance, forbids signals from the interior to the exterior but not in the opposite direction. Such a one-way causal restriction need not alter the asymptotic conversion rate of pure states. 

In contrast, communication is impossible in either direction when Alice and Bob perform their operations in causally disjoint spacetime regions. In Bell experiments, the measurement events are arranged to be spacelike separated, although the observers can communicate afterwards~\cite{Weihs98}. For observers confined to the two exterior regions of an eternal AdS black hole, communication remains impossible however long they wait~\cite{MaldacenaEternal}. In both cases, a natural framework for entanglement manipulation without communication is provided by local operations and shared randomness (LOSR)~\cite{SchmidRossetBuscemi,Schmid,GC}.

The role of classical communication in asymptotic pure-state transformations is particularly evident in entanglement distillation and dilution. Distillation can attain the entropy rate without classical communication~\cite{MatsumotoHayashi}, whereas dilution from maximally entangled states into nonuniform entangled pure states at the entropy rate requires a growing amount of classical communication~\cite{LoPopescu,HaydenWinter,HarrowLo}. This asymmetry suggests that asymptotic conversion under LOSR has a richer structure than under LOCC.

Here we completely characterize asymptotic bipartite pure-state transformations under LOSR. Beyond entanglement entropy, two properties of the Schmidt spectrum govern convertibility: the varentropy and the closed additive group generated by differences in Schmidt surprisals. A positive conversion rate is possible if and only if the target group is contained in the source group. Under this condition, the optimal product rate is the smaller of the entropy and varentropy ratios, whereas the optimal marginal rate is simply the entropy ratio. We further show that, 
while pure catalysts offer no advantage in exact transformations, correlated catalysis makes conversion possible whenever entanglement entropy does not increase and the group inclusion condition holds.

\textit{Setting.---}
Let $\ket{\psi_p}=\sum_i\sqrt{p_i}\ket{i}_A\ket{i}_B$ and $\psi_p=\ket{\psi_p}\!\bra{\psi_p}$, where $p$ is a finite Schmidt probability vector. Local operations (LO) are product quantum channels $\Lambda_A\otimes\Lambda_B$, and LOSR consists of convex mixtures of such channels~\cite{SchmidRossetBuscemi,Schmid}. One-shot conversion under these operations is characterized in Refs.~\cite{Schmid,GC}.

For $\mathcal C\in\{\mathrm{LO},\mathrm{LOSR}\}$, the product rate $R^{\mathrm{prod}}_{\mathcal C}(\psi_p\to\psi_q)$ is the supremum of $r>0$ for which there exists a sequence of channels $\Lambda_n\in\mathcal C$ whose outputs $\omega_n=\Lambda_n(\psi_p^{\otimes n})$ satisfy
\begin{equation}
 d(\omega_n,\psi_q^{\otimes m})\to0
 \label{eq:prod-def}
\end{equation}
as $n\to\infty$, where $m=\lfloor rn\rfloor$ and $d(\rho,\sigma)=\tfrac12\|\rho-\sigma\|_1$. For the marginal rate $R^{\mathrm{marg}}_{\mathcal C}(\psi_p\to\psi_q)$, we instead require
\begin{equation}
 \max_{1\le j\le m}d((\omega_n)_{A_jB_j},\psi_q)\to0.
 \label{eq:marg-def}
\end{equation}
For bipartite pure-state transformations, each of the two rates is the same under LO and LOSR, so we henceforth omit the subscript $\mathcal{C}$.

The entropy and varentropy are the mean and variance of the surprisal $-\log p_i$ sampled with probability $p_i$,
\begin{align*}
 H(p)&=-\sum_i p_i\log p_i,\\
 V(p)&=\sum_i p_i(-\log p_i-H(p))^2,
\end{align*}
In particular, maximally entangled states have zero varentropy, regardless of their entanglement entropy.

\textit{Main result.---}
We associate with each Schmidt probability distribution $p$ the closed additive subgroup of $\mathbb{R}$,
\begin{equation}
G(p)=\overline{\operatorname{span}_{\mathbb{Z}}
\{\log(p_i/p_j):p_i,p_j>0\}}.
\label{eq:group}
\end{equation}
Together with the entropy and the varentropy, this group determines both asymptotic conversion rates.

\begin{theorem}\label{thm:rates}
For entangled pure states $\psi_p$ and $\psi_q$, both asymptotic conversion rates vanish if $G(q)\nsubseteq G(p)$. If $G(q)\subseteq G(p)$, the product rate is
\begin{equation}
R^{\mathrm{prod}}(\psi_p\to\psi_q)
=\min\left\{
\frac{H(p)}{H(q)},\frac{V(p)}{V(q)}
\right\}
\label{eq:prod}
\end{equation}
for $V(q)>0$, with $R^{\mathrm{prod}}(\psi_p\to\psi_q)=H(p)/H(q)$ for $V(q)=0$, and the marginal rate is
\begin{equation}
 R^{\mathrm{marg}}(\psi_p\to\psi_q)
 =\frac{H(p)}{H(q)}.
 \label{eq:marg}
\end{equation}
\end{theorem}

The full proof can be found in the Supplemental Material (SM)~\cite{SM}; we sketch it after discussing the consequences of Theorem~\ref{thm:rates}.

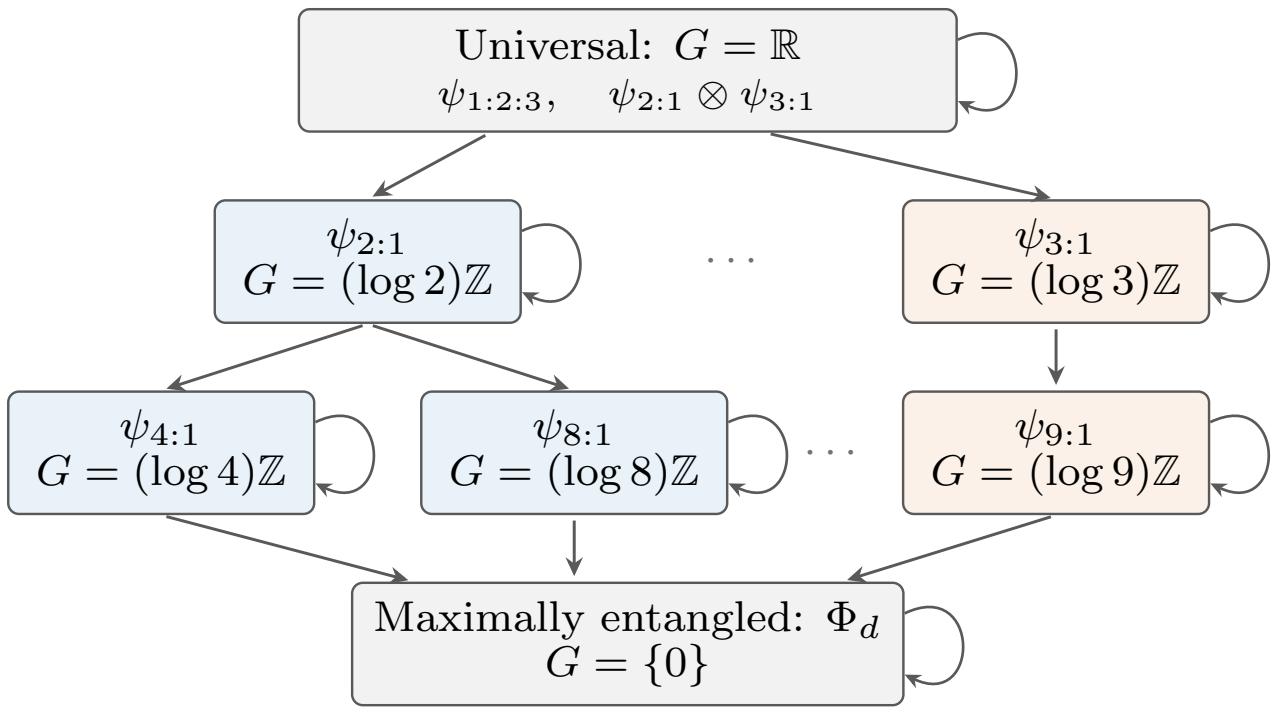
\begin{figure}[!t]
\centering
\resizebox{0.98\columnwidth}{!}{%
\begin{tikzpicture}[
  x=1cm,y=1cm,
  cls/.style={draw=black!65,line width=.45pt,rounded corners=2pt,
    fill=#1,minimum height=8mm,inner xsep=4pt,inner ysep=3pt,
    align=center,font=\footnotesize},
  branch/.style={minimum width=20mm},
  edge/.style={-{Stealth[length=3.5pt,width=3.2pt]},
    draw=black!65,line width=.55pt,shorten <=1pt,shorten >=1pt},
  self/.style={-{Stealth[length=3pt,width=2.7pt]},
    draw=black!65,line width=.5pt}
]
  \node[cls=black!5,minimum width=43mm] (top) at (3.75,3.75)
    {Universal: $G=\R$\\[-1pt]
     {\scriptsize$\psi_{1:2:3},\quad\psi_{2:1}\otimes\psi_{3:1}$}};

  \node[cls=branchblue!9,branch] (a21) at (2.05,2.50)
    {$\psi_{2:1}$\\[-1pt]{$G=(\log 2)\Z$}};
  \node[cls=branchorange!9,branch] (a31) at (6.55,2.50)
    {$\psi_{3:1}$\\[-1pt]{$G=(\log 3)\Z$}};
  \node[text=black!55,font=\footnotesize] at (4.45,2.50) {$\cdots$};

  \node[cls=branchblue!9,branch] (a41) at (0.70,1.25)
    {$\psi_{4:1}$\\[-1pt]{$G=(\log 4)\Z$}};
  \node[cls=branchblue!9,branch] (a81) at (3.40,1.25)
    {$\psi_{8:1}$\\[-1pt]{$G=(\log 8)\Z$}};
  \node[cls=branchorange!9,branch] (a91) at (6.55,1.25)
    {$\psi_{9:1}$\\[-1pt]{$G=(\log 9)\Z$}};
  \node[text=black!55,font=\footnotesize] at (5.10,1.25) {$\cdots$};

  \node[cls=black!5,minimum width=35mm] (bot) at (3.75,0)
    {Maximally entangled: $\Phi_d$\\[-1pt]{$G=\{0\}$}};

  \draw[edge] ([xshift=-9mm]top.south) -- (a21.north);
  \draw[edge] ([xshift=9mm]top.south) -- (a31.north);
  \draw[edge] (a21.south) -- (a41.north);
  \draw[edge] (a21.south) -- (a81.north);
  \draw[edge] (a31.south) -- (a91.north);
  \draw[edge] (a41.south) -- ([xshift=-14mm]bot.north);
  \draw[edge] (a81.south) -- (bot.north -| a81.south);
  \draw[edge] (a91.south) -- ([xshift=14mm]bot.north);

  \foreach \n in {top,a21,a31,a41,a81,a91,bot}{
    \draw[self] ([yshift=2mm]\n.east)
      .. controls +(.50cm,.24cm) and +(.50cm,-.24cm) ..
      ([yshift=-2mm]\n.east);
  }
\end{tikzpicture}}
\caption{Group structure of asymptotic pure-state conversion under LO and LOSR. Each box represents a class of states with the indicated group $G$. Generic Schmidt spectra of rank at least three give $G=\mathbb{R}$, nonuniform spectra contained in a geometric progression give $G=h\mathbb{Z}$ with $h>0$, and uniform spectra give $G=\{0\}$. An arrow from $G$ to $G'$ indicates $G'\subseteq G$. The subscripts denote relative Schmidt probabilities.}
\label{fig:order}
\end{figure}

\textit{Group structure.---}
Every closed additive subgroup of $\R$ is either $\{0\}$, $h\Z$ ($h>0$), or $\R$~\cite{Artin2011}. These three possibilities give rise to a hierarchy of pure states (Fig.~\ref{fig:order}) that differs markedly from that under LOCC. Remarkably, maximally entangled states of any Schmidt rank lie at the bottom of the hierarchy, with $G=\{0\}$. At the top are states with $G=\R$, which are universal resources capable of producing any finite-dimensional entangled pure state at a positive rate, even with arbitrarily little entanglement. Almost every two-qutrit pure state is universal, whereas no two-qubit pure state is.

Between these extremes lie states with nonuniform Schmidt spectra whose surprisal values fall on an equally spaced grid. Their groups take the form $h\Z$, where $h$ is the largest possible grid spacing. Conversion from $h\Z$ to $k\Z$ at a positive asymptotic rate is possible if and only if $k/h\in\mathbb{N}$.

While entropy and varentropy are additive under tensor products, the corresponding composition rules for the groups are
\begin{equation}
 G(p\otimes q)=\overline{G(p)+G(q)},\qquad
 G(p^{\otimes n})=G(p).
 \label{eq:composition}
\end{equation}
Thus, no number of copies of a nonuniversal state can make it universal, whereas combining distinct nonuniversal states can. For example, the two-qubit states $\psi_{2:1}$ and $\psi_{3:1}$, with Schmidt probabilities $(2/3,1/3)$ and $(3/4,1/4)$, respectively, belong to incomparable classes, yet their tensor product is universal since $\log 2/\log 3$ is irrational.

The same hierarchy governs nonlocal games~\cite{Yao2019,QinYao2021}. Given arbitrarily many copies, $\psi_p$ performs at least as well as $\psi_q$ in every two-player nonlocal game if and only if $G(q)\subseteq G(p)$ (Corollary~\ref{cor:S-games} in the SM).

\begin{table}[t]
\caption{Asymptotically reversible classes of entangled
bipartite pure states.}
\label{tab:reversibility}
\renewcommand{\arraystretch}{1.5}
\begin{ruledtabular}
\begin{tabular}{lc}
Transformation & Reversible class \\
\hline
LOCC (product/marginal) & All entangled pure states \\
LOSR (product)  & $\displaystyle
                  \left(G(p),\frac{V(p)}{H(p)}\right)$ \\
LOSR (marginal) & $G(p)$ \\

\end{tabular}
\end{ruledtabular}
\end{table}
\textit{Asymptotic reversibility.---}
Under LOCC, all entangled pure states belong to a single
asymptotically reversible class. Under LOSR, this class
splits into infinitely many reversible classes
(Table~\ref{tab:reversibility}), as
Theorem~\ref{thm:rates} implies the following.

\begin{corollary}[Asymptotic reversibility]\label{cor:reversibility}
For product transformations of entangled pure states,
\begin{gather}
 \Rp(\psi_p\to\psi_q)\Rp(\psi_q\to\psi_p)=1
 \notag\\[-2pt]
 \Longleftrightarrow\quad
 G(p)=G(q),\qquad
 \frac{V(p)}{H(p)}=\frac{V(q)}{H(q)}.
 \label{eq:reversibility}
\end{gather}
For marginal transformations, the condition is weaker:
\begin{gather}
 \Rm(\psi_p\to\psi_q)\Rm(\psi_q\to\psi_p)=1
 \notag\\[-2pt]
 \Longleftrightarrow\quad G(p)=G(q).
 \label{eq:marg-reversibility}
\end{gather}
\end{corollary}

The group $G(p)$ determines whether two states are mutually
convertible at positive rates, while the ratio $V(p)/H(p)$
further partitions each group class into asymptotically
reversible classes.
Allowing correlations among the output pairs thus restores
asymptotic reversibility within each group class, but not
between different group classes.

\textit{Marginal conversion and correlated catalysis.---}
While pure catalysts provide no advantage for exact
pure-state transformations under LOSR~\cite{Schmid},
correlated catalysts can substantially enlarge the set
of accessible transformations.

A marginal conversion rate of at least one implies
correlated catalytic conversion~\cite{GKS,AoPhilipStreltsov}.
Equation~\eqref{eq:marg} thus gives the following.

\begin{corollary}[Correlated catalysis]\label{cor:catalysis}
For entangled pure states $\psi_p$ and $\psi_q$,
\begin{equation}
 \left.
 \begin{aligned}
 H(p)&\geq H(q)\\
 G(q)&\subseteq G(p)
 \end{aligned}
 \right\}
 \Longrightarrow
 \psi_p\xrightarrow[\mathrm{cc}]{\mathrm{LOSR}}\psi_q,
 \label{eq:catalytic-condition}
\end{equation}
where the catalyst is returned exactly and the target
state is approximated arbitrarily well.
\end{corollary}

For a universal source state, $G(p)=\R$, the group condition is automatically satisfied. Since the entropy condition is also necessary, we obtain
\begin{equation}
 \psi_p\xrightarrow[\mathrm{cc}]{\mathrm{LOSR}}\psi_q
 \quad\Longleftrightarrow\quad H(p)\geq H(q).
 \label{eq:universal-catalysis}
\end{equation}
This is precisely the criterion for correlated catalytic pure-state transformations under LOCC. Hence, for a universal source state, every pure target accessible through correlated catalytic LOCC remains accessible without classical communication. For nonuniversal source states, the necessity of the group condition remains open.

\textit{Proof sketch of Theorem~\ref{thm:rates}.---}
Just as majorization characterizes exact pure-state conversion under LOCC~\cite{Nielsen99}, factorization of Schmidt vectors characterizes exact pure-state conversion under LO and LOSR~\cite{Schmid,GC}. To see why, recall that Alice and Bob can each implement a local channel by applying a local isometry and discarding an auxiliary system. Since the target state is pure, it must be uncorrelated with the discarded systems. Thus, exact conversion amounts to finding local isometries $V_A$ and $V_B$ such that \begin{equation}  (V_A\otimes V_B)\ket{\psi_p}  =\ket{\psi_q}\otimes\ket{\tau}, \end{equation} where $\ket{\tau}$ is an arbitrary bipartite pure state of the discarded systems. Since local isometries preserve the Schmidt spectrum, this is equivalent to $p=q\otimes t$ up to a permutation, where $t$ is the Schmidt vector of $\ket{\tau}$.

For approximate conversion, the one-shot formula of George and Chitambar~\cite{GC} quantifies how closely this factorization can be achieved. Applied to the conversion of $n$ copies of $\psi_p$ into $m$ copies of $\psi_q$, the optimal fidelity under both LO and LOSR is (Lemma~\ref{lem:oneshot} in the SM)
\begin{equation}
 F_n=\max_{t_n}
 F(p^{\otimes n},q^{\otimes m}\otimes t_n),
 \label{eq:oneshot}
\end{equation}
where $F(a,b)=(\sum_i\sqrt{a_i^\downarrow b_i^\downarrow})^2$. By the Fuchs--van de Graaf inequalities~\cite{FvdG}, a product rate $r$ is achievable if and only if there exists a sequence of Schmidt vectors $t_n$ such that
\begin{equation*}
 F(p^{\otimes n},q^{\otimes\lfloor rn\rfloor}\otimes t_n)
 \longrightarrow 1.
\end{equation*}
The key observation is that tensor products of Schmidt vectors correspond to sums of independent surprisals. This allows us to study approximate factorization through the fluctuations and the additive structure of the total surprisal.

\textit{Converse.---}
Since $\mathrm{LOSR}\subseteq\mathrm{LOCC}$, the entropy bound $rH(q)\leq H(p)$ follows from the corresponding LOCC rates~\cite{KH,GKS}. To derive the remaining constraints, we exploit the fact that tensor products of Schmidt vectors correspond to sums of independent surprisals. It is therefore natural to consider the characteristic function of the surprisal, 
\begin{equation}  
    \chi_p(u)=\sum_{j:p_j>0}p_j^{1-iu}, 
\end{equation} 
which satisfies $\chi_{p\otimes q}(u)=\chi_p(u)\chi_q(u)$. In particular, exact factorization $p=q\otimes t$ implies $|\chi_p(u)|\leq|\chi_q(u)|$ for all $u\in\R$, since $|\chi_t(u)|\leq1$.

To extend this observation to approximate conversion, we show that the characteristic function satisfies a dimension-independent continuity bound (Lemma~\ref{lem:characteristic} in the SM), \begin{equation}  |\chi_a(u)-\chi_b(u)|  \leq\sqrt{1+u^2}\,\|a^\downarrow-b^\downarrow\|_1. \end{equation} Combining this bound with Eq.~\eqref{eq:oneshot} and the Fuchs--van de Graaf inequalities gives \begin{equation}  |\chi_p(u)|^n\leq|\chi_q(u)|^m  +2\sqrt{(1+u^2)(1-F_n)}.  \label{eq:characteristic-bound} \end{equation} Both the varentropy and group constraints follow from this single inequality by choosing different frequencies $u$. (Proposition~\ref{prop:converse}
in the SM)

\textit{Product achievability.---}
Our goal is to construct a discarded Schmidt vector $t_n$ such that $F(p^{\otimes n},q^{\otimes m}\otimes t_n)\to1$. We first consider a maximally entangled discarded state, whose uniform Schmidt vector $u_D$ satisfies
\begin{equation}
 H(u_D)=\log D,\quad V(u_D)=0,\quad G(u_D)=\{0\}.
\end{equation}
It can thus absorb excess entropy without affecting the varentropy or group structure.

Suppose that an intermediate target $w$ satisfies
\begin{equation}
 G(p)=G(w)\neq\{0\},\qquad
 \frac{V(p)}{V(w)}<\frac{H(p)}{H(w)}.
 \label{eq:matching-condition}
\end{equation}
Choosing
\begin{equation}
 k_n=\left\lfloor\frac{nV(p)}{V(w)}\right\rfloor,\qquad
 \log D_n=nH(p)-k_nH(w)+O(1)
\end{equation}
matches the means and variances of the two total surprisals up to $O(1)$. Our central technical result (Lemma~\ref{lem:equivalence} in the SM) shows that $D_n$ can be chosen such that
\begin{equation}
 F(p^{\otimes n},w^{\otimes k_n}\otimes u_{D_n})
 \longrightarrow1.
 \label{eq:spectral-equivalence}
\end{equation}

Intuitively, the central limit theorem guarantees that the two total surprisals have the same limiting distribution after normalization. However, even a constant difference in surprisal corresponds to a multiplicative difference in Schmidt probabilities.
We therefore invoke local limit theorems~\cite{Gnedenko,Stone} to compare the two distributions on a finer scale. In the lattice case, $G(p)=G(w)=h\Z$ allows us to align the two lattices up to a vanishing rounding error by adjusting $\log D_n$ and compare probabilities point by point. In the nonlattice case, we compare probabilities over arbitrarily small fixed intervals. The fidelity bounds of Lemma~\ref{lem:fidelity} then yield Eq.~\eqref{eq:spectral-equivalence}.

We now return to the original target $q$. Suppose that $V(p)>0$
and $G(q)\subseteq G(p)$. Fix any $r>0$ satisfying
\begin{equation}
 rH(q)<H(p),\qquad rV(q)<V(p).
\end{equation}

To absorb the excess varentropy at negligible entropy cost, we enlarge the target to $w=q\otimes z$, where $z$ consists of sufficiently many copies of an auxiliary state with Schmidt vector
\begin{equation}
 s\propto(1,e^{-L},e^{-L-d}).
\end{equation}
The rare outcomes contribute to the entropy at order $Le^{-L}$ but to the varentropy at order $L^2e^{-L}$. As shown in Lemma~\ref{lem:auxiliary}, we can thus choose
\begin{equation}
 V(z)\approx\frac{V(p)}{r}-V(q),\quad
 H(z)\approx0,\quad G(z)=G(p),
\end{equation}
with the desired varentropy approached from below. 
Consequently,
\begin{equation}
 G(w)=G(p),\qquad
 r\leq\frac{V(p)}{V(w)}<\frac{H(p)}{H(w)}.
\end{equation}

Equation~\eqref{eq:spectral-equivalence} then gives
\begin{equation}
 F\bigl(p^{\otimes n},
 q^{\otimes k_n}\otimes z^{\otimes k_n}\otimes u_{D_n}\bigr)
 \longrightarrow1.
\end{equation}
Since $k_n\geq\lfloor rn\rfloor$, keeping only $\lfloor rn\rfloor$
target pairs establishes achievability.

Finally, if $V(p)=0$, the group condition forces both spectra to be uniform, and the entropy rate follows directly by matching Schmidt ranks.

\textit{Marginal achievability.---}
Marginal conversion allows correlations between output pairs. We exploit this freedom to suppress the fluctuations of the total surprisal while keeping each individual pair close to the target state.

To this end, consider $k$ copies of $\psi_q$ and let $S_k$ be the sum of their independent surprisals. We construct a correlated pure state $\Omega_k$ whose Schmidt vector $b_k$ is obtained by conditioning $q^{\otimes k}$ on the event that $S_k$ lies in a suitably chosen interval of width $O(k^{1/3})$. This immediately gives $V(b_k)=O(k^{2/3})$, while the normalization leaves all ratios between the retained Schmidt probabilities unchanged, so that $G(b_k)\subseteq G(q)$.

More precisely, Lemma~\ref{lem:blocks} establishes
the existence of pure states $\Omega_k$ satisfying
\begin{gather}
 \max_{1\leq j\leq k}
 d\bigl((\Omega_k)_{A_jB_j},\psi_q\bigr)\to0,
 \notag\\
 G(b_k)\subseteq G(q),\qquad
 \frac{H(b_k)}{k}\leq H(q)+o(1),\qquad
 \frac{V(b_k)}{k}\to0.
\end{gather}

Suppose that $G(q)\subseteq G(p)$ and $V(q)>0$, so that $V(p)>0$. Since each block contains $k$ output pairs, applying the product conversion result to $\Omega_k$ gives a rate of
\begin{equation}
 kR^{\mathrm{prod}}(\psi_p\to\Omega_k)
 =\min\left\{
 \frac{H(p)}{H(b_k)/k},
 \frac{V(p)}{V(b_k)/k}
 \right\}
\end{equation}
output pairs per input copy. As $k\to\infty$, the varentropy per pair vanishes, and hence the varentropy constraint disappears.
Every rate below $H(p)/H(q)$ is thus achievable by first taking the number of input copies to infinity at fixed $k$ and subsequently letting $k\to\infty$. If $V(q)=0$, product conversion already achieves the entropy rate.

Together with Proposition~\ref{prop:converse}, this establishes the optimal marginal conversion rate and completes the proof of Theorem~\ref{thm:rates}.

\textit{Discussion.---}
We have completely characterized asymptotic transformations of bipartite pure states under local operations with and without shared randomness. Unlike in LOCC, where entanglement entropy alone determines the optimal conversion rate, transformations without communication are governed by three distinct quantities: entropy, varentropy, and the group structure of the Schmidt spectrum. Allowing correlations among the output copies removes the varentropy constraint but leaves the group constraint intact, thereby restoring asymptotic reversibility within each group class.

It is interesting that a similar conversion law emerges in quantum thermodynamics. For Hamiltonians with commensurate energy gaps, Yamanouchi and Shiraishi~\cite{YamanouchiShiraishi2026} recently showed that the optimal pure-state conversion rate under thermal operations is given by the smaller of the free-energy and energy-variance ratios, subject to a time-translation symmetry constraint. Whether these two conversion laws share a common physical origin remains an intriguing question.

In the infinite-copy limit, the three classes $G(p)=\{0\},h\Z,\R$ correspond respectively to local von Neumann factors of type $\mathrm{II}_1$, $\mathrm{III}_{e^{-h}}$, and $\mathrm{III}_1$~\cite{ArakiWoods,Connes1973}.
Our universal resource states thus correspond precisely to type $\mathrm{III}_1$ factors, which also exhibit universal embezzlement~\cite{vanLuijkEtAl2024}. 

How much classical communication is needed to overcome the varentropy constraint on product conversion, and how much to overcome the group constraint common to both settings? Another open question is whether correlated catalysis is strictly more powerful than marginal reducibility under LOSR. The hierarchy of pure states induced by group inclusion may further shed light on their relative power as resources for Bell nonlocality in the many-copy regime. A broader challenge is to extend our characterization of optimal asymptotic conversion rates to arbitrary bipartite mixed states.

\textit{AI Use Disclosure.---}
The authors used ChatGPT (OpenAI, ChatGPT 6.2 and 6.3) to explore proof strategies, check intermediate mathematical derivations, and improve the clarity of the manuscript. The authors independently verified the mathematical arguments and take full responsibility for the content of this work.

This work was supported by the National Science Centre Poland (Grant No. 2022/46/E/ST2/00115 and 2024/55/B/ST2/01590).

\bibliography{ref}

\clearpage
\onecolumngrid
\begin{center}
\textbf{\large Supplemental Material}
\end{center}

\setcounter{equation}{0}
\renewcommand{\theequation}{S\arabic{equation}}
\renewcommand{\theHequation}{S\arabic{equation}}
\renewcommand{\thelemma}{S\arabic{lemma}}
\renewcommand{\theHlemma}{S\arabic{lemma}}
\renewcommand{\theproposition}{S\arabic{proposition}}
\renewcommand{\theHproposition}{S\arabic{proposition}}

In this Supplemental Material, we prove Theorem~\ref{thm:rates} of the main text.
Using the one-shot conversion formula of George and Chitambar~\cite{GC}, we reduce product conversion to a comparison of Schmidt vectors.
We derive the converse bounds using characteristic functions and establish product achievability using local limit theorems.
Finally, we obtain the marginal rate by applying the product rate formula to suitably constructed correlated states.

\section*{Preliminaries}

\subsection*{Schmidt vectors and fidelity}

Throughout, $a$, $b$, $p$, $q$, $t$, and $w$ denote finite probability vectors, and $\log$ is the natural logarithm. Each such vector $p$ defines the bipartite pure state
\begin{equation}
 \ket{\psi_p}=\sum_j\sqrt{p_j}\,\ket{j}_A\ket{j}_B,\qquad
 \psi_p=\ket{\psi_p}\!\bra{\psi_p},
\end{equation}
with Schmidt vector $p$. Since local unitaries are reversible local operations, all rates considered here depend on a pure state only through its Schmidt vector. We write $a^\downarrow=(a^\downarrow_1,a^\downarrow_2,\ldots)$ for the entries of $a$ in decreasing order, continued by zeros, so that vectors of different lengths can be compared entrywise. The fidelity between two Schmidt vectors and their $\ell_1$ distance are
\begin{equation}
 F(a,b)=\Bigl(\sum_j\sqrt{a^\downarrow_jb^\downarrow_j}\Bigr)^2,\qquad
 \norm{a^\downarrow-b^\downarrow}_1=\sum_j\bigl|a^\downarrow_j-b^\downarrow_j\bigr|.
 \label{eq:S-fidelity}
\end{equation}
By the rearrangement inequality, $\sqrt{F(a,b)}$ is the largest value of $\sum_i\sqrt{a_ib_{\pi(i)}}$ over all one-to-one pairings $i\mapsto\pi(i)$ between entries of $a$ and entries of $b$.

For quantum states, we use the fidelity $F(\rho,\sigma)=\norm{\sqrt\rho\sqrt\sigma}_1^2$ and the trace distance $d(\rho,\sigma)=\tfrac12\norm{\rho-\sigma}_1$, which satisfy the Fuchs--van de Graaf inequalities~\cite{FvdG}
\begin{equation}
 1-\sqrt{F(\rho,\sigma)}\leq d(\rho,\sigma)\leq\sqrt{1-F(\rho,\sigma)}.
 \label{eq:S-FvdG}
\end{equation}
The same inequalities hold for probability distributions, with the classical fidelity and the total variation distance
$d(P,Q)=\tfrac12\sum_x|P(x)-Q(x)|$. Applied to $a^\downarrow$ and
$b^\downarrow$, they give
\begin{equation}
 \norm{a^\downarrow-b^\downarrow}_1\leq2\sqrt{1-F(a,b)}.
 \label{eq:S-l1}
\end{equation}
Finally, $u_D=(1/D,\ldots,1/D)$ denotes the uniform vector of length $D$, the Schmidt vector of a maximally entangled state of Schmidt rank $D$.

\subsection*{Surprisal, entropy, varentropy, and group}

The surprisal of $p$ is the random variable $X_p$ that takes the value $-\log p_i$ with probability $p_i$,
\begin{equation}
 \Pr(X_p=x)=\sum_{j:\,p_j>0,\ -\log p_j=x}p_j.
\end{equation}
Its mean and variance are the entropy and the varentropy,
\begin{equation}
 H(p)=\E[X_p]=-\sum_{j:\,p_j>0}p_j\log p_j,\qquad
 V(p)=\Var(X_p)=\sum_{j:\,p_j>0}p_j\bigl(-\log p_j-H(p)\bigr)^2,
\end{equation}
and the group
\begin{equation}
 G(p)=\overline{\operatorname{span}_{\Z}\{\log(p_j/p_k):p_j,p_k>0\}}
\end{equation}
is the closed subgroup of $\R$ generated by the differences between the values of $X_p$.

The entries of $a\otimes b$ are the products $a_ib_j$, whose surprisals are the sums $(-\log a_i)+(-\log b_j)$. Hence $X_{a\otimes b}$ has the
same distribution as $X_a+X_b$ with $X_a$ and $X_b$ independent, and
\begin{equation}
 H(a\otimes b)=H(a)+H(b),\qquad
 V(a\otimes b)=V(a)+V(b),\qquad
 G(a\otimes b)=\overline{G(a)+G(b)},
 \label{eq:S-additivity}
\end{equation}
where $G(a)+G(b)=\{x+y:x\in G(a),\,y\in G(b)\}$. For the last identity, note that
\begin{equation}
 \log\frac{a_jb_l}{a_kb_m}=\log\frac{a_j}{a_k}+\log\frac{b_l}{b_m},
\end{equation}
and that the choices $l=m$ and $j=k$ recover the generators of $G(a)$ and $G(b)$, respectively. In particular, $G(p^{\otimes n})=G(p)$ for all $n$, and the uniform vector satisfies
\begin{equation}
 H(u_D)=\log D,\qquad V(u_D)=0,\qquad G(u_D)=\{0\}.
 \label{eq:S-uniform}
\end{equation}

\subsection*{Structure of the group}
Every closed additive subgroup of $\R$ is either $\{0\}$, $h\Z$ for some $h>0$, or $\R$~\cite{Artin2011}. For $G(p)$, the three cases have a direct interpretation in terms of the surprisal, which determines the form of the local limit theorem used below. Let $\Gamma$ be the subgroup of $\R$ generated by the differences between the values of $X_p$, so that $G(p)=\overline{\Gamma}$, and fix a value $x_0$ of $X_p$. All values of $X_p$ lie in $x_0+\Gamma$, and we distinguish the following cases.
\begin{itemize}
 \item[(i)] If $\Gamma=\{0\}$, then $G(p)=\{0\}$ and $X_p$ is constant.
 This is the case if and only if $p$ is uniform on its support, or equivalently, $V(p)=0$.
 \item[(ii)] If $\Gamma=h\Z$ with $h>0$, then $G(p)=h\Z$ and $X_p$ is a lattice variable with maximal span $h$: its values lie in $x_0+h\Z$, and if they lie in $a'+h'\Z$ for some $a'\in\R$ and $h'>0$, then $h\Z=\Gamma\subseteq h'\Z$, so that $h'\leq h$. Equivalently, the nonzero entries of $p$ lie in a geometric progression with ratio $e^{-h}$, and $h$ is the largest number with this property.
 \item[(iii)] If $\Gamma$ is dense, then $G(p)=\R$ and $X_p$ is nonlattice: its values do not lie in any set $a'+h'\Z$ with $h'>0$,
 since this would imply $\Gamma\subseteq h'\Z$.
\end{itemize}

\subsection*{Asymptotic rates}

Local operations (LO) are product channels $\Lambda_A\otimes\Lambda_B$, and LOSR consists of their convex combinations. For $\mathcal C\in\{\LO,\LOSR\}$, a rate $r\geq0$ is achievable for product conversion of $\psi_p$ into $\psi_q$ if there exist channels $\Lambda_n\in\mathcal C$ whose outputs $\omega_n=\Lambda_n(\psi_p^{\otimes n})$ satisfy
\begin{equation}
 \lim_{n\to\infty}d\bigl(\omega_n,\psi_q^{\otimes m_n}\bigr)=0,
 \qquad m_n=\lfloor rn\rfloor,
 \label{eq:S-prod-def}
\end{equation}
and for marginal conversion if
\begin{equation}
 \lim_{n\to\infty}\max_{1\leq j\leq m_n}
 d\bigl((\omega_n)_{A_jB_j},\psi_q\bigr)=0.
 \label{eq:S-marg-def}
\end{equation}
The rates $R^{\mathrm{prod}}_{\mathcal C}(\psi_p\to\psi_q)$ and $R^{\mathrm{marg}}_{\mathcal C}(\psi_p\to\psi_q)$ are the suprema of the respective achievable rates. Since discarding output pairs is a local operation, every rate below an achievable rate is achievable.
Since the trace distance does not increase under partial traces, product conversion implies marginal conversion. Together with $\LO\subseteq\LOSR$, this gives
\begin{equation}
 R^{\mathrm{prod}}_{\LO}\leq R^{\mathrm{prod}}_{\LOSR}\leq
 R^{\mathrm{marg}}_{\LOSR},\qquad
 R^{\mathrm{prod}}_{\LO}\leq R^{\mathrm{marg}}_{\LO}\leq
 R^{\mathrm{marg}}_{\LOSR}.
 \label{eq:S-ordering}
\end{equation}

We interpret ratios with zero denominator, including $0/0$, as $+\infty$. With this convention, Theorem~\ref{thm:rates} and the trivial cases of separable states can be stated jointly: for
$\mathcal C\in\{\LO,\LOSR\}$,
\begin{align}
 R^{\mathrm{prod}}_{\mathcal C}(\psi_p\to\psi_q)&=
 \begin{cases}
 \min\left\{\dfrac{H(p)}{H(q)},\dfrac{V(p)}{V(q)}\right\},
 & G(q)\subseteq G(p),\\[10pt]
 0, & G(q)\nsubseteq G(p),
 \end{cases}
 \label{eq:S-prod-rate}\\[6pt]
 R^{\mathrm{marg}}_{\mathcal C}(\psi_p\to\psi_q)&=
 \begin{cases}
 \dfrac{H(p)}{H(q)}, & G(q)\subseteq G(p),\\[10pt]
 0, & G(q)\nsubseteq G(p).
 \end{cases}
 \label{eq:S-marg-rate}
\end{align}
For example, separable targets, with $H(q)=V(q)=0$, yield infinite rates, and maximally entangled targets, with $V(q)=0<H(q)$, yield the entropy ratio. By Eq.~\eqref{eq:S-ordering}, it suffices to prove the upper bounds for LOSR and the lower bounds for LO. The upper bounds are established in Proposition~\ref{prop:converse}, and the lower bounds in the sections on product and marginal achievability.

\section*{Reduction to Schmidt vectors}

Without communication, a target state can only be obtained from a pure input by embedding the input into larger local systems and discarding part of them. The one-shot conversion formula of George and Chitambar~\cite{GC} expresses this as a factorization of Schmidt vectors into a target part and a discarded part.

\begin{lemma}[One-shot conversion~{\cite[Theorem~4]{GC}}]\label{lem:oneshot}
For finite probability vectors $a$ and $b$,
\begin{equation}
 \max_{\Lambda\in\LOSR}F\bigl(\Lambda(\psi_a),\psi_b\bigr)
 =\max_{\Lambda\in\LO}F\bigl(\Lambda(\psi_a),\psi_b\bigr)
 =\max_tF(a,b\otimes t),
 \label{eq:S-oneshot}
\end{equation}
where the last maximum is over finite probability vectors $t$.
\end{lemma}

For completeness, we recall the argument.

\begin{proof}
Since $F(\rho,\psi_b)=\bra{\psi_b}\rho\ket{\psi_b}$ is linear in $\rho$, its maximum over LOSR, the convex hull of LO, is attained in LO. Let $\Lambda=\Lambda_A\otimes\Lambda_B\in\LO$ have Stinespring isometries $V_A:A\to A'E_A$ and $V_B:B\to B'E_B$. Then $\ket{\Phi}=(V_A\otimes V_B)\ket{\psi_a}$ has Schmidt vector $a$ across $A'E_A{:}B'E_B$, and $\Lambda(\psi_a)=\Tr_{E_AE_B}\ket{\Phi}\!\bra{\Phi}$. Thus,
\begin{equation}
 F\bigl(\Lambda(\psi_a),\psi_b\bigr)
 =\max_{\ket{\tau}}
 \bigl|(\bra{\psi_b}\otimes\bra{\tau})\ket{\Phi}\bigr|^2,
 \label{eq:S-overlap}
\end{equation}
where the maximum is pure states $\ket{\tau}$ on $E_AE_B$. If $\ket{\tau}$ has Schmidt vector $t$, then $\ket{\psi_b}\otimes\ket{\tau}$ has Schmidt vector $b\otimes t$ across the same bipartition. Applying von Neumann's trace inequality to the coefficient matrices of the two pure states gives
\begin{equation}
 \bigl|(\bra{\psi_b}\otimes\bra{\tau})\ket{\Phi}\bigr|
 \leq\sum_j\sqrt{a_j^\downarrow(b\otimes t)_j^\downarrow}.
\end{equation}
For any $t$, equality is attained by choosing $V_A$ and $V_B$ to align the Schmidt bases of $\ket{\Phi}$ and $\ket{\psi_b}\otimes\ket{\tau}$ in decreasing order of their Schmidt probabilities. Maximizing over $t$ completes the proof.
\end{proof}

Lemma~\ref{lem:oneshot} turns product conversion into a condition on Schmidt vectors. Since $\psi_q^{\otimes m}$ has Schmidt vector $q^{\otimes m}$, a rate $r>0$ is achievable for product conversion under $\mathcal C\in\{\LO,\LOSR\}$ if and only if there exist finite probability vectors $t_n$ such that
\begin{equation}
 \lim_{n\to\infty}F\bigl(p^{\otimes n},q^{\otimes m_n}\otimes t_n\bigr)=1,
 \qquad m_n=\lfloor rn\rfloor.
 \label{eq:S-criterion}
\end{equation}
Indeed, if $\omega_n=\Lambda_n(\psi_p^{\otimes n})$ satisfies Eq.~\eqref{eq:S-prod-def}, then Lemma~\ref{lem:oneshot} and Eq.~\eqref{eq:S-FvdG} provide $t_n$ with
\begin{equation}
 F\bigl(p^{\otimes n},q^{\otimes m_n}\otimes t_n\bigr)
 \geq F\bigl(\omega_n,\psi_q^{\otimes m_n}\bigr)
 \geq\bigl[1-d\bigl(\omega_n,\psi_q^{\otimes m_n}\bigr)\bigr]^2
 \longrightarrow1.
\end{equation}
Conversely, for $t_n$ satisfying Eq.~\eqref{eq:S-criterion}, the proof of Lemma~\ref{lem:oneshot} provides $\Lambda_n\in\LO$ with
\begin{equation}
 d\bigl(\omega_n,\psi_q^{\otimes m_n}\bigr)
 \leq\sqrt{1-F\bigl(p^{\otimes n},q^{\otimes m_n}\otimes t_n\bigr)}
 \longrightarrow0.
\end{equation}
Here $t_n$ is the Schmidt vector of the part of the output that is discarded. In particular, the product rates under LO and LOSR coincide.

\section*{Converse bounds}

We now show that the conditions in Theorem~\ref{thm:rates} are necessary. The entropy bound is inherited from LOCC. The varentropy bound and the group inclusion condition follow from an inequality relating the characteristic functions of the source and target surprisals.

\begin{lemma}[Characteristic function]\label{lem:characteristic}
For a finite probability vector $a$, let
\begin{equation}
 \chi_a(u)=\E\bigl[e^{iuX_a}\bigr]=\sum_{j:\,a_j>0}a_j^{1-iu},
 \qquad u\in\R.
\end{equation}
For all finite probability vectors $a$ and $b$ and all $u\in\R$, the following hold:
\begin{itemize}
 \item[(i)] $|\chi_a(u)|\leq1$ and $\chi_{a\otimes b}(u)=\chi_a(u)\chi_b(u)$;
 \item[(ii)] $|\chi_a(u)-\chi_b(u)|\leq\sqrt{1+u^2}\,
 \norm{a^\downarrow-b^\downarrow}_1$;
 \item[(iii)] $\log|\chi_a(u)|=-\tfrac12u^2V(a)+O(u^3)$ as $u\to0$;
 \item[(iv)] $|\chi_a(u)|=1$ if and only if $uG(a)\subseteq2\pi\Z$.
\end{itemize}
\end{lemma}

\begin{proof}
Property (i) follows from the triangle inequality and from the independence in Eq.~\eqref{eq:S-additivity}. For (ii), let $x\geq y>0$.
Since $|s^{-iu}|=1$ for $s>0$,
\begin{equation}
 \bigl|x^{1-iu}-y^{1-iu}\bigr|
 =\Bigl|\int_y^x(1-iu)s^{-iu}\,ds\Bigr|
 \leq\sqrt{1+u^2}\,(x-y).
\end{equation}
By continuity and symmetry, the bound holds for all $x,y\geq0$ with $|x-y|$ on the right-hand side. Summing over the entries of $a^\downarrow$ and $b^\downarrow$ gives (ii). The factor $\sqrt{1+u^2}$ is independent of the dimension, which is essential below as the number of copies grows. For (iii), Taylor expansion around $u=0$ gives $\chi_a(u)=1+iuH(a)-\tfrac12u^2\E[X_a^2]+O(u^3)$, and hence $|\chi_a(u)|^2=1-u^2V(a)+O(u^3)$. For (iv), note that $\chi_a(u)$ is a convex combination of the unit-modulus numbers $e^{-iu\log a_i}$. Hence $|\chi_a(u)|=1$ if and only if all of them coincide, that is, if and only if $u\log(a_i/a_j)\in2\pi\Z$ for all $a_i,a_j>0$. Since $\{x\in\R:ux\in2\pi\Z\}$ is a closed subgroup of $\R$, this is equivalent to $uG(a)\subseteq2\pi\Z$.
\end{proof}

Combining Lemma~\ref{lem:characteristic}(i) and (ii) with Eq.~\eqref{eq:S-l1}, we obtain, for all finite probability vectors $a$, $b$, and $t$,
\begin{equation}
 |\chi_a(u)|
 \leq|\chi_b(u)|\,|\chi_t(u)|
 +\sqrt{1+u^2}\,\norm{a^\downarrow-(b\otimes t)^\downarrow}_1
 \leq|\chi_b(u)|+2\sqrt{(1+u^2)\bigl[1-F(a,b\otimes t)\bigr]}.
 \label{eq:S-char-bound}
\end{equation}
Thus, if $a$ is close to $b\otimes t$, then $|\chi_a|$ cannot exceed $|\chi_b|$ by much: the independent surprisal of the discarded system can only decrease the modulus of the characteristic function.

\begin{proposition}[Converse bounds]\label{prop:converse}
Let $r>0$. If $r$ is achievable for product conversion of $\psi_p$ into $\psi_q$ under LOSR, then
\begin{equation}
 rH(q)\leq H(p),\qquad rV(q)\leq V(p),\qquad G(q)\subseteq G(p).
 \label{eq:S-product-necessary}
\end{equation}
If $r$ is achievable for marginal conversion under LOSR, then
\begin{equation}
 rH(q)\leq H(p),\qquad G(q)\subseteq G(p).
 \label{eq:S-marginal-necessary}
\end{equation}
\end{proposition}

\begin{proof}
\textit{Entropy bound.} Since $\LOSR\subseteq\LOCC$, both rates are bounded by the corresponding rates under LOCC. For pure states, the LOCC product rate~\cite{KH} and the LOCC marginal rate~\cite{GKS} are both equal to $H(p)/H(q)$, which gives $rH(q)\leq H(p)$ in both cases.

\textit{Varentropy bound.} Suppose that $r$ is achievable for product conversion. By Eq.~\eqref{eq:S-criterion}, there exist $t_n$ such that $F_n=F(p^{\otimes n},q^{\otimes m_n}\otimes t_n)\to1$. Applying Eq.~\eqref{eq:S-char-bound} to $a=p^{\otimes n}$, $b=q^{\otimes m_n}$, and $t=t_n$, and using the multiplicativity in Lemma~\ref{lem:characteristic}(i), we obtain
\begin{equation}
 |\chi_p(u)|^n\leq|\chi_q(u)|^{m_n}+2\sqrt{(1+u^2)(1-F_n)}
 \qquad\text{for all }u\in\R.
 \label{eq:S-char-copies}
\end{equation}
We evaluate this inequality at $u=z/\sqrt n$ with fixed $z\neq0$, that is, on the scale of the Gaussian fluctuations of the total surprisal.
By Lemma~\ref{lem:characteristic}(iii) and $m_n/n\to r$,
\begin{equation}
 |\chi_p(z/\sqrt n)|^n\longrightarrow e^{-z^2V(p)/2},\qquad
 |\chi_q(z/\sqrt n)|^{m_n}\longrightarrow e^{-rz^2V(q)/2},
\end{equation}
while the last term in Eq.~\eqref{eq:S-char-copies} vanishes. Hence $e^{-z^2V(p)/2}\leq e^{-rz^2V(q)/2}$, that is, $rV(q)\leq V(p)$. 
Intuitively, by additivity and nonnegativity of varentropy, the target copies alone cannot have more varentropy than the input, giving $rV(q)\leq V(p)$.

\textit{Group inclusion.} If a positive marginal rate is achievable, then a single copy of $\psi_q$ can be obtained with vanishing error, by discarding all output pairs except the first one. The same holds for a positive product rate, since product conversion implies marginal conversion. It therefore suffices to show that
\begin{equation}
 \sup_{n\geq1,\,\Lambda\in\LOSR}
 F\bigl(\Lambda(\psi_p^{\otimes n}),\psi_q\bigr)=1
 \quad\Longrightarrow\quad G(q)\subseteq G(p).
 \label{eq:S-single-copy}
\end{equation}
If the left-hand side holds, Lemma~\ref{lem:oneshot} provides integers $n_j$ and vectors $t_j$ with $F_j=F(p^{\otimes n_j},q\otimes t_j)\to1$, and Eq.~\eqref{eq:S-char-bound} gives
\begin{equation}
 |\chi_p(u)|^{n_j}\leq|\chi_q(u)|+2\sqrt{(1+u^2)(1-F_j)}.
\end{equation}
Hence $|\chi_p(u)|=1$ implies $|\chi_q(u)|=1$. By Lemma~\ref{lem:characteristic}(iv), $uG(p)\subseteq2\pi\Z$ thus implies $uG(q)\subseteq2\pi\Z$, for every $u\in\R$. If $G(p)=h\Z$, the choice $u=2\pi/h$ gives $G(q)\subseteq h\Z$. If $G(p)=\{0\}$, every $u$ is allowed, and $G(q)=\{0\}$. If $G(p)=\R$, the inclusion is trivial. Thus $G(q)\subseteq G(p)$ in all cases.
\end{proof}

Moreover, if $G(q)\nsubseteq G(p)$, choosing $u_*$ such that $|\chi_p(u_*)|=1>|\chi_q(u_*)|$ in Eq.~\eqref{eq:S-char-bound} gives
$F_{\LOSR}(\psi_p^{\otimes n}\to\psi_q)
 \le 1-\frac{(1-|\chi_q(u_*)|)^2}{4(1+u_*^2)}$
for all $n$.

\section*{Asymptotic equivalence of Schmidt vectors}
To establish convergence in fidelity, we first derive sufficient conditions in terms of the closeness of the corresponding surprisal distributions.
Using local limit theorems, we then identify a special case in which the discarded system can be taken to be maximally entangled (Lemma~\ref{lem:equivalence}). In this case, choosing $k_n=\lfloor nV(p)/V(w)\rfloor$ matches the total varentropies up to $O(1)$, while the maximally entangled state compensates for the entropy difference.
We will subsequently derive general product achievability from this special case.

\subsection*{Fidelity bounds}

We use the trace distance between the coarse-grained surprisal distributions to bound the fidelity between the two Schmidt vectors from below.

\begin{lemma}[Fidelity bounds]\label{lem:fidelity}
Let $a$ and $b$ be finite probability vectors.
\begin{itemize}
 \item[(i)] For $\gamma>0$ and $j\in\Z$, let $I_j=[j\gamma,(j+1)\gamma)$,
 $P_j=\Pr(X_a\in I_j)$, and $Q_j=\Pr(X_b\in I_j)$. Then
 \begin{equation}
  \sqrt{F(a,b)}\geq e^{-\gamma}\bigl(1-d(P,Q)\bigr).
 \end{equation}
 \item[(ii)] For $\epsilon\in\R$, let $P(x)=\Pr(X_a=x)$ and
 $Q(x)=\Pr(X_b-\epsilon=x)$. Then
 \begin{equation}
  \sqrt{F(a,b)}\geq e^{-|\epsilon|/2}\bigl(1-d(P,Q)\bigr).
 \end{equation}
\end{itemize}
\end{lemma}

\begin{proof}
By the rearrangement inequality below Eq.~\eqref{eq:S-fidelity}, every one-to-one pairing $\pi$ between entries of $a$ and entries of $b$ gives the lower bound $\sqrt{F(a,b)}\geq\sum_i\sqrt{a_ib_{\pi(i)}}$. We construct suitable pairings. For (i), let $N_j^a$ and $N_j^b$ be the numbers of nonzero entries of $a$ and $b$, respectively, whose surprisals lie in $I_j$. These entries lie in $(e^{-(j+1)\gamma},e^{-j\gamma}]$, and therefore
\begin{equation}
 P_j\leq N_j^ae^{-j\gamma},\qquad Q_j\leq N_j^be^{-j\gamma}.
 \label{eq:S-counting}
\end{equation}
For each $j$, we pair $\min\{N_j^a,N_j^b\}$ of these entries of $a$ one-to-one with $\min\{N_j^a,N_j^b\}$ of these entries of $b$. Each such pair contributes more than $e^{-(j+1)\gamma}$ to $\sum_i\sqrt{a_ib_{\pi(i)}}$, and Eq.~\eqref{eq:S-counting} gives $\min\{N_j^a,N_j^b\}\geq e^{j\gamma}\min\{P_j,Q_j\}$. Hence
\begin{equation}
 \sqrt{F(a,b)}
 \geq\sum_je^{-(j+1)\gamma}\min\{N_j^a,N_j^b\}
 \geq e^{-\gamma}\sum_j\min\{P_j,Q_j\}
 =e^{-\gamma}\bigl(1-d(P,Q)\bigr).
\end{equation}
For (ii), let $N_a(x)$ be the number of entries of $a$ equal to $e^{-x}$ and $N_b(x)$ the number of entries of $b$ equal to $e^{-x-\epsilon}$, so that $P(x)=N_a(x)e^{-x}$ and $Q(x)=N_b(x)e^{-x-\epsilon}$. For each $x$, we pair $\min\{N_a(x),N_b(x)\}$ entries of each kind, and every such pair contributes $e^{-x-\epsilon/2}$. Hence
\begin{equation}
 \sqrt{F(a,b)}
 \geq\sum_x\min\{N_a(x),N_b(x)\}\,e^{-x-\epsilon/2}
 =\sum_x\min\bigl\{P(x)e^{-\epsilon/2},Q(x)e^{\epsilon/2}\bigr\}
 \geq e^{-|\epsilon|/2}\bigl(1-d(P,Q)\bigr),
\end{equation}
which proves (ii).
\end{proof}

Part (i) will be applied to nonlattice surprisals, and part (ii) to surprisals that lie on a common lattice up to a small shift.

\subsection*{Local limit theorems}

To apply Lemma~\ref{lem:fidelity}, we need to compare the distributions of the total surprisals on fixed scales. The central limit theorem alone is insufficient because intervals of fixed length shrink to zero under the $\sqrt N$ normalization. Local limit theorems, by contrast, provide estimates at individual lattice points for lattice variables and on intervals of fixed length for nonlattice variables.

Let
\begin{equation}
 g_v(x)=\frac{1}{\sqrt{2\pi v}}
 \exp\Bigl(-\frac{x^2}{2v}\Bigr),\qquad v>0,
\end{equation}
be the centered Gaussian density with variance $v$. Let $S_N=\sum_{i=1}^N X_i$, where the $X_i$ are independent copies of a finitely supported random variable $X$ with mean $\mu$ and variance $v>0$.

\begin{lemma}[Local limit theorems~\cite{Gnedenko,Stone}]\label{lem:llt}
Let $S_N$ be as above.
\begin{itemize}
 \item[(i)] If the values of $X$ lie in $a+h\Z$ and $h>0$ is the maximal span, then
 \begin{equation}
  \sup_{x\in Na+h\Z}\bigl|\Pr(S_N=x)-h\,g_{Nv}(x-N\mu)\bigr|=o(N^{-1/2}).
 \end{equation}
 \item[(ii)] If $X$ is nonlattice, then for every $\gamma>0$,
 \begin{equation}
  \sup_{x\in\R}\bigl|\Pr\bigl(S_N\in[x,x+\gamma)\bigr)
  -\gamma\,g_{Nv}(x-N\mu)\bigr|=o(N^{-1/2}).
 \end{equation}
\end{itemize}
\end{lemma}

By the group structure discussed above, part (i) applies
to $X_p$ when $G(p)=h\Z$, and part (ii) when $G(p)=\R$.

We also use that the Gaussian density is asymptotically
insensitive to bounded changes in its mean and variance.
Indeed, since
\begin{equation}
 \partial_x g_v(x)=-\frac{x}{v}g_v(x),\qquad
 \partial_v g_v(x)=\frac{x^2/v-1}{2v}g_v(x),
\end{equation}
we have
\begin{equation}
 \sup_x|\partial_x g_v(x)|=O(v^{-1}),\qquad
 \sup_x|\partial_v g_v(x)|=O(v^{-3/2}).
\end{equation}
Thus, for $v_n=\Theta(n)$ and bounded sequences
$\alpha_n$ and $\beta_n$, the mean value theorem gives
\begin{equation}
 \sup_{x\in\R}\bigl|g_{v_n+\alpha_n}(x-\beta_n)-g_{v_n}(x)\bigr|
 =O(n^{-1})=o(n^{-1/2}).
 \label{eq:S-gauss}
\end{equation}

\subsection*{Statement and proof}

\begin{lemma}[Asymptotic equivalence]\label{lem:equivalence}
Let $p$ and $w$ be finite probability vectors with
\begin{equation}
 G(p)=G(w)\neq\{0\},\qquad\frac{H(p)}{V(p)}>\frac{H(w)}{V(w)},
 \label{eq:S-equivalence-assumptions}
\end{equation}
and let $k_n=\lfloor nV(p)/V(w)\rfloor$. Then there exist positive integers $D_n$ with $\log D_n=nH(p)-k_nH(w)+O(1)$ such that
\begin{equation}
 \lim_{n\to\infty}F\bigl(p^{\otimes n},w^{\otimes k_n}\otimes u_{D_n}\bigr)=1.
 \label{eq:S-equivalence}
\end{equation}
\end{lemma}

The idea behind Lemma~\ref{lem:equivalence} is simple. Choosing $k_n$ matches the total varentropies up to $O(1)$, while tensoring with $u_{D_n}$ increases the entropy by $\log D_n$ without changing the varentropy or the group. The condition $G(p)=G(w)$ ensures that the two surprisal distributions are either both nonlattice or lattice with the same span. The strict inequality in Eq.~\eqref{eq:S-equivalence-assumptions} ensures that the entropy gap $nH(p)-k_nH(w)$ grows linearly in $n$, allowing us to choose $\log D_n$ with arbitrarily high precision.

\begin{proof}
Since $G(p)=G(w)\neq\{0\}$, both $V(p)$ and $V(w)$ are positive. By the choice of $k_n$,
\begin{equation}
 0\leq nV(p)-k_nV(w)<V(w).
 \label{eq:S-variance-match}
\end{equation}
Hence the entropy gap $A_n=nH(p)-k_nH(w)$ satisfies
\begin{equation}
 A_n=\beta n+O(1),\qquad\beta=H(p)-\frac{V(p)}{V(w)}H(w)>0,
\end{equation}
where $\beta>0$ is equivalent to the inequality in Eq.~\eqref{eq:S-equivalence-assumptions}.

\textit{Choice of $D_n$.}
We first choose a real number $L_n=A_n+O(1)$ as the desired shift of the total surprisal of $w^{\otimes k_n}$. If $G(p)=\R$, we set $L_n=A_n$. If $G(p)=h\Z$, the values of $X_p$ and $X_w$ lie in $a_p+h\Z$ and $a_w+h\Z$, respectively. We choose $L_n$ to be a point of $na_p-k_na_w+h\Z$ nearest to $A_n$, so that
\begin{equation}
 |L_n-A_n|\leq h/2,\qquad
 k_na_w+L_n+h\Z=na_p+h\Z.
 \label{eq:S-lattice-shift}
\end{equation}
Thus, shifting the total surprisal of $w^{\otimes k_n}$ by $L_n$ aligns the two lattices.

In both cases, $L_n=\beta n+O(1)$. Set $D_n=\max\{1,\lfloor e^{L_n}\rfloor\}$ and $\epsilon_n=\log D_n-L_n$. Since $1-e^{-L_n}<D_ne^{-L_n}\leq1$ for sufficiently large $n$, we have
\begin{equation}
 |\epsilon_n|\leq-\log(1-e^{-L_n})
 \leq2e^{-L_n}\longrightarrow0.
 \label{eq:S-rounding}
\end{equation}
In particular, $\log D_n=A_n+O(1)$.

\textit{Total surprisals.} By Eq.~\eqref{eq:S-additivity}, the surprisal $S_n$ of $p^{\otimes n}$ is a sum of $n$ independent copies of $X_p$, and the surprisal of $w^{\otimes k_n}\otimes u_{D_n}$ is $T_n=\widetilde T_n+\epsilon_n$, where
\begin{equation}
 \widetilde T_n=\sum_{l=1}^{k_n}X_w^{(l)}+L_n
\end{equation}
is a sum of $k_n$ independent copies $X_w^{(l)}$ of $X_w$, shifted by $L_n$. With $\mu_n=nH(p)$ and $v_n=nV(p)$, Eqs.~\eqref{eq:S-variance-match}--\eqref{eq:S-rounding} give
\begin{equation}
 \E[S_n]=\mu_n,\qquad\Var(S_n)=v_n,\qquad
 \E[T_n]=\E[\widetilde T_n]+\epsilon_n=\mu_n+O(1),\qquad
 \Var(T_n)=\Var(\widetilde T_n)=v_n+O(1).
 \label{eq:S-moments}
\end{equation}
Since $k_n=\Theta(n)$, Lemma~\ref{lem:llt} and Eq.~\eqref{eq:S-gauss} allow us to use the same Gaussian density $g_{v_n}(x-\mu_n)$ in both local limit approximations, up to errors of $o(n^{-1/2})$. We now make this precise in the two cases.

\textit{Lattice case.} Suppose that $G(p)=G(w)=h\Z$. Then $S_n$ takes values in $na_p+h\Z$, and by Eq.~\eqref{eq:S-lattice-shift}, $\widetilde T_n$ takes values in $k_na_w+L_n+h\Z=na_p+h\Z$. Let $P_n(x)=\Pr(S_n=x)$ and $Q_n(x)=\Pr(\widetilde T_n=x)$ for $x\in na_p+h\Z$. Since $X_p$ and $X_w$ both have maximal span $h$, Lemma~\ref{lem:llt}(i) and Eq.~\eqref{eq:S-gauss} give
\begin{equation}
 \sup_x\bigl|P_n(x)-h\,g_{v_n}(x-\mu_n)\bigr|=o(n^{-1/2}),\qquad
 \sup_x\bigl|Q_n(x)-h\,g_{v_n}(x-\mu_n)\bigr|=o(n^{-1/2}).
\end{equation}
For the second estimate, note that $Q_n(x)=\Pr(\sum_lX_w^{(l)}=x-L_n)$ is approximated by $h\,g_{k_nV(w)}(x-L_n-k_nH(w))$, and that $k_nV(w)=v_n+O(1)$ and $L_n+k_nH(w)=\mu_n+O(1)$. Hence $\sup_x|P_n(x)-Q_n(x)|=o(n^{-1/2})$. This uniform bound controls the total variation distance on the $O(\sqrt n)$ lattice points that carry most of the probability. For $K>0$, the set $C_{n,K}=\{x\in na_p+h\Z:|x-\mu_n|\leq K\sqrt n\}$ contains at most $2K\sqrt n/h+1$ points, so that
\begin{equation}
 \sum_{x\in C_{n,K}}\bigl|P_n(x)-Q_n(x)\bigr|
 \leq\Bigl(\frac{2K\sqrt n}{h}+1\Bigr)o(n^{-1/2})=o(1).
\end{equation}
Outside $C_{n,K}$, Chebyshev's inequality and Eq.~\eqref{eq:S-moments} give
\begin{equation}
 \sum_{x\notin C_{n,K}}P_n(x)\leq\frac{V(p)}{K^2},\qquad
 \sum_{x\notin C_{n,K}}Q_n(x)
 \leq\frac{v_n+O(1)}{\bigl(K\sqrt n-O(1)\bigr)^2}
 =\frac{V(p)}{K^2}+o(1).
\end{equation}
Combining these bounds, $\limsup_{n\to\infty}d(P_n,Q_n)\leq V(p)/K^2$ for every $K>0$, and therefore $d(P_n,Q_n)\to0$. Since $Q_n$ is the distribution of $T_n-\epsilon_n$, Lemma~\ref{lem:fidelity}(ii) and Eq.~\eqref{eq:S-rounding} yield
\begin{equation}
 \sqrt{F\bigl(p^{\otimes n},w^{\otimes k_n}\otimes u_{D_n}\bigr)}
 \geq e^{-|\epsilon_n|/2}\bigl(1-d(P_n,Q_n)\bigr)\longrightarrow1.
\end{equation}

\textit{Nonlattice case.} Suppose that $G(p)=G(w)=\R$. Fix $\gamma>0$, let $I_j=[j\gamma,(j+1)\gamma)$, and let $P_{n,j}=\Pr(S_n\in I_j)$ and $Q_{n,j}=\Pr(T_n\in I_j)$. Since $X_p$ and $X_w$ are nonlattice, Lemma~\ref{lem:llt}(ii) and Eq.~\eqref{eq:S-gauss} give, uniformly in $j$,
\begin{equation}
 P_{n,j}=\gamma\,g_{v_n}(j\gamma-\mu_n)+o(n^{-1/2}),\qquad
 Q_{n,j}=\gamma\,g_{v_n}(j\gamma-\mu_n)+o(n^{-1/2}),
\end{equation}
where the second estimate follows as in the lattice case from $Q_{n,j}=\Pr(\sum_lX_w^{(l)}\in I_j-\log D_n)$ and $k_nH(w)+\log D_n=\mu_n+O(1)$. Thus $\sup_j|P_{n,j}-Q_{n,j}|=o(n^{-1/2})$. We proceed as in the lattice case, with the at most $2K\sqrt n/\gamma+2$ intervals $I_j$ that intersect $[\mu_n-K\sqrt n,\mu_n+K\sqrt n]$ in place of $C_{n,K}$. The remaining intervals lie in $\{x:|x-\mu_n|>K\sqrt n\}$, whose probability under $S_n$ and $T_n$ is bounded by Chebyshev's inequality as before. This gives $d(P_n,Q_n)\to0$ for the distributions $P_n=(P_{n,j})_j$ and $Q_n=(Q_{n,j})_j$, and Lemma~\ref{lem:fidelity}(i) yields
\begin{equation}
 \liminf_{n\to\infty}
 \sqrt{F\bigl(p^{\otimes n},w^{\otimes k_n}\otimes u_{D_n}\bigr)}
 \geq e^{-\gamma}.
\end{equation}
Since $D_n$ does not depend on $\gamma$, letting $\gamma\to0$ proves Eq.~\eqref{eq:S-equivalence}.
\end{proof}
The condition $G(p)=G(w)$ in Lemma~\ref{lem:equivalence} cannot be relaxed to $G(w)\subseteq G(p)$.
If $G(w)$ is a proper subgroup of $G(p)$, there is a frequency $u$ with $|\chi_w(u)|=1>|\chi_p(u)|$; for instance, $u=2\pi/h'$ if $G(w)=h'\Z$. Since $|\chi_{u_D}|=1$ for every $D$, Lemma~\ref{lem:characteristic} and Eq.~\eqref{eq:S-l1} give, for all positive integers $k$ and $D$,
\begin{equation}
 1-|\chi_p(u)|^n
 \leq\bigl|\chi_{w^{\otimes k}\otimes u_D}(u)-\chi_{p^{\otimes n}}(u)\bigr|
 \leq2\sqrt{(1+u^2)\bigl[1-F\bigl(p^{\otimes n},w^{\otimes k}\otimes u_D\bigr)\bigr]},
\end{equation}
so that the fidelity remains bounded away from one as $n\to\infty$. A uniform vector can thus compensate for differences in entropy, but not for differences in group structure.
To establish product achievability in general, we must therefore allow the discarded system to have a nonuniform Schmidt vector.

\section*{Product achievability}

To apply Lemma~\ref{lem:equivalence}, we enlarge the target $q$ to $w=q\otimes z$ by choosing an auxiliary Schmidt vector $z$ such that
\begin{equation}
 G(w)=G(p),\qquad \frac{H(w)}{V(w)}<\frac{H(p)}{V(p)}.
\end{equation}
The key is to increase the varentropy of the target at an arbitrarily small entropy cost. The following lemma provides the required auxiliary vectors.

\begin{lemma}[Auxiliary states]\label{lem:auxiliary}
For every closed subgroup $G\in\{h\Z:h>0\}\cup\{\R\}$, there exist finite probability vectors $s_N$, $N\in\mathbb N$, such that
\begin{equation}
 G(s_N)=G,\qquad V(s_N)>0,\qquad
 \lim_{N\to\infty}V(s_N)=0,\qquad
 \lim_{N\to\infty}\frac{H(s_N)}{V(s_N)}=0.
\end{equation}
\end{lemma}

\begin{proof}
For $L,d>0$, consider the probability vector
\begin{equation}
 s=\frac{(1,e^{-L},e^{-L-d})}{Z},\qquad Z=1+e^{-L}+e^{-L-d}.
\end{equation}
Its surprisal takes the values $\log Z$, $L+\log Z$, and $L+d+\log Z$, so that
\begin{align}
 H(s)&=\log Z+\frac{Le^{-L}+(L+d)e^{-L-d}}{Z},\\
 V(s)&=\frac{L^2e^{-L}+(L+d)^2e^{-L-d}}{Z}
 -\biggl(\frac{Le^{-L}+(L+d)e^{-L-d}}{Z}\biggr)^2.
\end{align}
For fixed $d$ and $L\to\infty$, we have $\log Z=O(e^{-L})$, and therefore
\begin{equation}
 H(s)=(1+e^{-d})Le^{-L}\bigl(1+o(1)\bigr),\qquad
 V(s)=(1+e^{-d})L^2e^{-L}\bigl(1+o(1)\bigr).
\end{equation}
Hence $V(s)\to0$ and $H(s)/V(s)=(1+o(1))/L\to0$, while $V(s)>0$ since $s$ is not uniform. Moreover, $G(s)=\overline{L\Z+d\Z}$. For $G=h\Z$, we choose $(L,d)=(Nh,h)$, which gives $G(s)=h\Z$. For $G=\R$, we choose $(L,d)=(N,\sqrt2)$, which gives $G(s)=\R$ since $\sqrt2$ is irrational. Letting $N\to\infty$ proves the claim.
\end{proof}

\textit{Proof of the product rate.} By Proposition~\ref{prop:converse} and Eq.~\eqref{eq:S-ordering}, it remains to show that
\begin{equation}
 R^{\mathrm{prod}}_{\LO}(\psi_p\to\psi_q)
 \geq\min\left\{\frac{H(p)}{H(q)},\frac{V(p)}{V(q)}\right\}
 \qquad\text{whenever }G(q)\subseteq G(p).
 \label{eq:S-product-lower}
\end{equation}
If $H(q)=0$, the target is a product state, which can be prepared locally at any rate. If the right-hand side vanishes, there is nothing to prove. Otherwise, we fix
\begin{equation}
 0<r<\min\left\{\frac{H(p)}{H(q)},\frac{V(p)}{V(q)}\right\},
 \qquad m_n=\lfloor rn\rfloor,
\end{equation}
and construct vectors $t_n$ that satisfy Eq.~\eqref{eq:S-criterion}.

\textit{Case $V(p)>0$.} In this case, $rH(q)<H(p)$ and $rV(q)<V(p)$, so that the varentropy gap $c=V(p)/r-V(q)$ is positive. We enlarge the target to $w=q\otimes z$, where $z$ has negligible entropy and varentropy close to $c$. The goal is to make $rV(w)$ arbitrarily close to $V(p)$ from below while keeping $rH(w)<H(p)$. Since $V(p)>0$, the group $G(p)$ is nontrivial, and Lemma~\ref{lem:auxiliary} provides vectors $s_N$ with $G(s_N)=G(p)$. Let $l_N=\lfloor c/V(s_N)\rfloor$, which is positive for all sufficiently large $N$, and $z_N=s_N^{\otimes l_N}$. By
Eq.~\eqref{eq:S-additivity},
\begin{equation}
 0\leq c-V(z_N)<V(s_N),\qquad
 0\leq H(z_N)=l_NH(s_N)\leq c\,\frac{H(s_N)}{V(s_N)},
\end{equation}
so that $V(z_N)\to c$ and $H(z_N)\to0$ as $N\to\infty$. For $w_N=q\otimes z_N$, Eq.~\eqref{eq:S-additivity} and $G(q)\subseteq G(p)=G(z_N)$ gives $G(w_N)=G(p)$. Moreover,
\begin{equation}
 V(w_N)\leq V(q)+c=\frac{V(p)}{r},\qquad
 \lim_{N\to\infty}\biggl(\frac{H(p)}{V(p)}-\frac{H(w_N)}{V(w_N)}\biggr)
 =\frac{H(p)-rH(q)}{V(p)}>0.
\end{equation}
We fix $N$ such that $l_N\geq1$ and the difference within the limit from (S66) is positive, and write $z=z_N$ and $w=q\otimes z$. Then
\begin{equation}
 G(w)=G(p),\qquad\frac{V(p)}{V(w)}\geq r,\qquad
 \frac{H(p)}{V(p)}>\frac{H(w)}{V(w)}.
\end{equation}
Lemma~\ref{lem:equivalence} provides integers $D_n$ such that $F(p^{\otimes n},w^{\otimes k_n}\otimes u_{D_n})\to1$, where $k_n=\lfloor nV(p)/V(w)\rfloor\geq m_n$. Up to a permutation of
entries, which does not affect the fidelity,
\begin{equation}
 w^{\otimes k_n}\otimes u_{D_n}=q^{\otimes m_n}\otimes t_n,\qquad
 t_n=q^{\otimes(k_n-m_n)}\otimes z^{\otimes k_n}\otimes u_{D_n}.
\end{equation}
Hence $t_n$ satisfies Eq.~\eqref{eq:S-criterion}. In the resulting protocol, the surplus target copies, the auxiliary systems, and the maximally entangled state are discarded. This case includes targets with $V(q)=0$.

\textit{Case $V(p)=0$.} In this case, $p=u_d$ is uniform, so that $G(p)=\{0\}$, and $G(q)\subseteq G(p)$ forces $q=u_\ell$. Since $H(q)>0$ and the right-hand side of Eq.~\eqref{eq:S-product-lower} is positive, we have $d,\ell\geq2$ and $r<\log d/\log\ell$. Let $D_n=\lfloor d^n/\ell^{m_n}\rfloor$, which is positive and satisfies $\ell^{m_n}D_n\leq d^n$. Since $F(u_N,u_M)=M/N$ for $M\leq N$,
\begin{equation}
 F\bigl(u_{d^n},u_{\ell^{m_n}}\otimes u_{D_n}\bigr)
 =\frac{\ell^{m_n}D_n}{d^n}
 \geq1-\frac{\ell^{m_n}}{d^n}
 \geq1-e^{-n(\log d-r\log\ell)}\longrightarrow1,
\end{equation}
so that $t_n=u_{D_n}$ satisfies Eq.~\eqref{eq:S-criterion}.

In both cases, $r$ is achievable. Since $r$ was arbitrary, this proves Eq.~\eqref{eq:S-product-lower}, which together with Proposition~\ref{prop:converse} establishes Eq.~\eqref{eq:S-prod-rate}.

\section*{Marginal achievability}

For marginal conversion, the output pairs may be correlated. We exploit this freedom by producing correlated blocks $\Omega_k$ of $k$ target pairs, in which the total surprisal is confined to a window of width $o(\sqrt k)$. Such blocks have varentropy $o(k)$, so that the varentropy constraint of the product rate disappears per target pair, while each individual pair remains close to $\psi_q$.

\begin{lemma}[Correlated blocks]\label{lem:blocks}
Let $q$ be a finite probability vector, $h>\max_{i:\,q_i>0}(-\log q_i)$, $k$ a positive integer, and $L=\lfloor k^{1/3}\rfloor$. There exists a pure state $\Omega_k$ of $k$ pairs $A_1B_1,\ldots,A_kB_k$, invariant under permutations of the pairs, whose Schmidt vector $b_k$ with respect to $A_1\cdots A_k{:}B_1\cdots B_k$ satisfies
\begin{equation}
 G(b_k)\subseteq G(q),\qquad
 H(b_k)\leq k\Bigl(H(q)+\frac hL\Bigr),\qquad
 V(b_k)\leq\frac{kh^2}{4L},
 \label{eq:S-block-properties}
\end{equation}
and whose marginals satisfy
\begin{equation}
 \max_{1\leq j\leq k}d\bigl((\Omega_k)_{A_jB_j},\psi_q\bigr)\leq\frac1L.
 \label{eq:S-block-marginals}
\end{equation}
\end{lemma}

\begin{proof}
Let $\mathcal I=\{i:q_i>0\}$, and let $\mathbf I=(I_1,\ldots,I_k)$ be a sequence of independent random indices with $\Pr(I_j=i)=q_i$. A sequence $\mathbf i=(i_1,\ldots,i_k)\in\mathcal I^k$ thus occurs with probability $q_{\mathbf i}=\prod_jq_{i_j}$, the corresponding Schmidt probability of $\psi_q^{\otimes k}$. Let $X_j=-\log q_{I_j}$ be the surprisal of the $j$th pair, which satisfies $0\leq X_j<h$, and let $S_k=\sum_jX_j$ be the total surprisal.

\textit{Choice of the window.} 
For $a\in\Z$, consider the events
\begin{equation}
 E_a=\bigl\{\mathbf i\in\mathcal I^k:
 ah\leq S_k(\mathbf i)<(a+L)h\bigr\},\qquad
 F_a=\bigl\{\mathbf i\in\mathcal I^k:
 ah\leq S_k(\mathbf i)-X_1(\mathbf i)<(a+L-1)h\bigr\}.
\end{equation}
Since $0\leq X_1<h$, we have $F_a\subseteq E_a$. The event $F_a$ depends only on the pairs $2,\ldots,k$ and guarantees that $E_a$ occurs for every value of $X_1$. For every $x\in\R$ and every nonnegative integer $M$, exactly $M$ integers $a$ satisfy $x/h-M<a\leq x/h$. Applied to $S_k$ and $S_k-X_1$, this shows that every outcome lies in exactly $L$ of the events $E_a$ and in exactly $L-1$ of the events $F_a$. Hence $\sum_a\Pr(E_a)=L$ and $\sum_a\Pr(F_a)=L-1$. Since the weights $\Pr(E_a)/L$ form a probability distribution,
\begin{equation}
 \max_{a:\,\Pr(E_a)>0}\Pr(F_a\mid E_a)
 \geq\sum_{a:\,\Pr(E_a)>0}\frac{\Pr(E_a)}{L}\Pr(F_a\mid E_a)
 =\frac1L\sum_a\Pr(F_a)=1-\frac1L.
\end{equation}
We fix a maximizing $a$ and write $E=E_a$, $F=F_a$, and $\alpha=\Pr(F\mid E)\geq1-1/L$.

\textit{The block.} Let $b_k(\mathbf i)=\Pr(\mathbf I=\mathbf i\mid E)$, that is, $b_k(\mathbf i)=q_{\mathbf i}/\Pr(E)$ if $ah\leq-\log q_{\mathbf i}<(a+L)h$, and $b_k(\mathbf i)=0$ otherwise.
Define
\begin{equation}
 \ket{\Omega_k}=\sum_{\mathbf i\in E}\sqrt{b_k(\mathbf i)}\,
 \ket{\mathbf i}_A\ket{\mathbf i}_B,\qquad
 \ket{\mathbf i}_A=\ket{i_1}_{A_1}\cdots\ket{i_k}_{A_k},
\end{equation}
and similarly for $B$. Thus $\ket{\Omega_k}$ is obtained by retaining only the terms in the Schmidt decomposition of $\ket{\psi_q}^{\otimes k}$ whose surprisal lies in the window $[ah,(a+L)h)$ for the maximizing $a$ chosen above, and renormalizing. Its Schmidt vector is $b_k$, and since the window condition is invariant under permutations of the pairs, so is $\Omega_k$.

\textit{Marginals.} By permutation symmetry, it suffices to consider the first pair. For $\mathbf t=(i_2,\ldots,i_k)\in\mathcal I^{k-1}$, let $q_{\mathbf t}=\prod_{j=2}^kq_{i_j}$ and $\ket{e_{\mathbf t}}=\bigotimes_{j=2}^k\ket{i_j}_{A_j}\ket{i_j}_{B_j}$.
Then
\begin{equation}
 \ket{\Omega_k}=\sum_{\mathbf t}\ket{v_{\mathbf t}}\otimes\ket{e_{\mathbf t}},
 \qquad
 \ket{v_{\mathbf t}}=\sqrt{\frac{q_{\mathbf t}}{\Pr(E)}}
 \sum_{i\in\mathcal I:\,(i,\mathbf t)\in E}\sqrt{q_i}\,
 \ket{i}_{A_1}\ket{i}_{B_1}.
\end{equation}
If $ah\leq-\log q_{\mathbf t}<(a+L-1)h$, then $(i,\mathbf t)$ lies in $F\subseteq E$ for every $i\in\mathcal I$, and $\ket{v_{\mathbf t}}=\sqrt{q_{\mathbf t}/\Pr(E)}\,\ket{\psi_q}$. These $\mathbf t$ have total weight $\sum q_{\mathbf t}=\Pr(F)$. Since the vectors $\ket{e_{\mathbf t}}$ are orthonormal,
\begin{equation}
 (\Omega_k)_{A_1B_1}
 =\sum_{\mathbf t}\ket{v_{\mathbf t}}\!\bra{v_{\mathbf t}}
 \geq\frac{\Pr(F)}{\Pr(E)}\,\psi_q=\alpha\,\psi_q.
\end{equation}
Hence $(\Omega_k)_{A_1B_1}=\alpha\psi_q+\Delta$ with $\Delta\geq0$ and $\Tr\Delta=1-\alpha$, and
\begin{equation}
 d\bigl((\Omega_k)_{A_1B_1},\psi_q\bigr)
 =\tfrac12\bigl\|\Delta-(1-\alpha)\psi_q\bigr\|_1
 \leq1-\alpha\leq\frac1L.
\end{equation}

\textit{Group.} For $\mathbf i,\mathbf i'\in E$, we have $\log[b_k(\mathbf i)/b_k(\mathbf i')] =\sum_j\log(q_{i_j}/q_{i'_j})\in G(q)$, so that $G(b_k)\subseteq G(q)$.

\textit{Entropy.} On $E$, the surprisal of $b_k$ is $S_k+\log\Pr(E)$. Hence $H(b_k)=\E[S_k\mid E]+\log\Pr(E)\leq\E[S_k\mid E]=k\,\E[X_1\mid E]$, where the last step uses permutation symmetry. Since $F$ does not depend on $X_1$, we have $\E[X_1\mathbf 1_F]=H(q)\Pr(F)$, and since $X_1<h$,
\begin{equation}
 \E[X_1\mid E]
 =\frac{\E[X_1\mathbf 1_F]+\E[X_1\mathbf 1_{E\setminus F}]}{\Pr(E)}
 \leq\alpha H(q)+(1-\alpha)h\leq H(q)+\frac hL.
\end{equation}
where the last inequality follows from $1-\alpha=\Pr(E\setminus F\mid E)\leq1/L$. Consequently, $H(b_k)\leq k(H(q)+h/L)$.

\textit{Varentropy.} On $E$, the total surprisal deviates from the center $c=(a+L/2)h$ of the window by at most $Lh/2$. Hence
\begin{equation}
 V(b_k)=\Var(S_k\mid E)\leq\E\bigl[(S_k-c)^2\bigm|E\bigr]
 \leq\frac{L^2h^2}{4}\leq\frac{kh^2}{4L},
\end{equation}
where the last step uses $L^3\leq k$.
\end{proof}

\textit{Proof of the marginal rate.} By Proposition~\ref{prop:converse} and Eq.~\eqref{eq:S-ordering}, it remains to show that $R^{\mathrm{marg}}_{\LO}(\psi_p\to\psi_q)\geq H(p)/H(q)$ whenever $G(q)\subseteq G(p)$. If $V(q)=0$, this follows from Eq.~\eqref{eq:S-prod-rate}, since product conversion implies marginal conversion. We therefore assume $V(q)>0$, so that $G(q)\neq\{0\}$, which implies $G(p)\neq\{0\}$ and $V(p)>0$.

Fix $0<r<H(p)/H(q)$ and $h>\max_{i:q_i>0}(-\log q_i)$. Let $m_n=\lfloor rn\rfloor$ and define the optimal marginal error
\begin{equation}
 \delta_n=\inf_{\Lambda\in\LO}
 \max_{1\leq j\leq m_n}
 d\bigl(\Lambda(\psi_p^{\otimes n})_{A_jB_j},\psi_q\bigr).
\end{equation}
The blocks of Lemma~\ref{lem:blocks} satisfy $G(b_k)\subseteq G(q)\subseteq G(p)$. Hence Eqs.~\eqref{eq:S-prod-rate} and~\eqref{eq:S-block-properties} give
\begin{equation}
 kR^{\mathrm{prod}}_{\LO}(\psi_p\to\Omega_k)
 \geq\min\left\{\frac{H(p)}{H(q)+h/L},
 \frac{4LV(p)}{h^2}\right\}
 \longrightarrow\frac{H(p)}{H(q)}.
\end{equation}
Thus, for every sufficiently large $k$, there exists an achievable product rate $r'>r/k$ for $\Omega_k$. Since $k\lfloor r'n\rfloor\geq m_n$ for sufficiently large $n$, we can produce $\lfloor r'n\rfloor$ blocks with vanishing error and discard the surplus pairs. By the triangle inequality, contractivity of the trace distance under partial traces, and Eq.~\eqref{eq:S-block-marginals},
\begin{equation}
 \limsup_{n\to\infty}\delta_n
 \leq\max_{1\leq j\leq k}
 d\bigl((\Omega_k)_{A_jB_j},\psi_q\bigr)
 \leq\frac1L.
\end{equation}
Letting $k\to\infty$ gives $\delta_n\to0$. Hence $r$ is achievable, and since $r<H(p)/H(q)$ was arbitrary, this proves Eq.~\eqref{eq:S-marg-rate} and completes the proof of Theorem~\ref{thm:rates}.

\section*{Nonlocal games}

Let $W$ be a two-player one-round nonlocal game and $\omega(W,\rho)$ the maximum winning probability when the players share $\rho$ and perform local measurements without communication. Following Refs.~\cite{Yao2019,QinYao2021}, we define
\begin{equation}
 \omega^*(W,\psi_p)
 =\sup_{n\geq1}\omega(W,\psi_p^{\otimes n}).
\end{equation}
Each player may perform joint measurements on all local copies. Shared randomness does not increase the winning probability, since it only averages over strategies.

\setcounter{corollary}{0}
\renewcommand{\thecorollary}{S\arabic{corollary}}
\renewcommand{\theHcorollary}{S\arabic{corollary}}

\begin{corollary}\label{cor:S-games}
For any two entangled bipartite pure states
$\psi_p$ and $\psi_q$,
\begin{equation}
 G(q)\subseteq G(p)
 \quad\Longleftrightarrow\quad
 \omega^*(W,\psi_p)\geq\omega^*(W,\psi_q)
 \quad\text{for every }W.
\end{equation}
\end{corollary}

\begin{proof}
Suppose $G(q)\subseteq G(p)$. By Theorem~\ref{thm:rates}, the product conversion rate from $\psi_p$ to $\psi_q$ is positive. The players can thus approximate any finite number of copies of $\psi_q$ using sufficiently many copies of $\psi_p$, and hence simulate any strategy based on $\psi_q$ with arbitrarily small error.

Conversely, suppose $G(q)\nsubseteq G(p)$. Choose $g>0$ in $G(q)\setminus G(p)$ and consider the two-qubit state $\psi_s$ with Schmidt vector
\begin{equation}
 s=\frac{(e^g,1)}{e^g+1}.
\end{equation}
By construction,
\begin{equation}
 G(s)=g\Z\subseteq G(q),\qquad
 G(s)\nsubseteq G(p).
\end{equation}
Choose a tilted CHSH game $W$ that robustly self-tests $\psi_s$~\cite{AMP12,BP15,BMP18}. By Theorem~\ref{thm:rates}, copies of $\psi_q$ can approximate $\psi_s$ and hence approach the optimal quantum winning probability of $W$. If copies of $\psi_p$ could do the same, robust self-testing would allow the players to extract $\psi_s$ by local isometries followed by discarding auxiliary systems, with arbitrarily small error. Thus,
\begin{equation}
 \sup_{n\geq1,\,\Lambda\in\LO}
 F\bigl(\Lambda(\psi_p^{\otimes n}),\psi_s\bigr)=1.
\end{equation}
By Eq.~\eqref{eq:S-single-copy}, this would imply $G(s)\subseteq G(p)$, a contradiction. Hence $\omega^*(W,\psi_p)<\omega^*(W,\psi_q)$.
\end{proof}

\end{document}